\documentclass[12pt,aps,prd,preprint,nofootinbib,superscriptaddress,floatfix,a4paper]{revtex4}
\usepackage{amsmath,amssymb,graphicx}
\usepackage{xcolor}
\usepackage[caption=false]{subfig}
\usepackage[colorlinks=true,allcolors=blue!55!black]{hyperref}
\usepackage{orcidlink}
\graphicspath{{figures/}}
\newcommand{\dd}{\mathrm{d}}
\newcommand{\AdS}{\mathrm{AdS}}
\newcommand{\sech}{\operatorname{sech}}

\hypersetup{pdftitle={Five-dimensional thick branes in nonlocal gravity}}

\begin{document}
\title{Five-dimensional thick branes in nonlocal gravity}

\author{F. M. Belchior\,\orcidlink{0009-0006-8675-7849}}
\email{fernandobelcks7@gmail.com}
\affiliation{Departamento de F\'isica, Centro de Ci\^encias Exatas e da Natureza (CCEN), Universidade Federal da Para\'iba (UFPB), 58051-970, Jo\~ao Pessoa, Para\'iba, Brazil}

\author{F. C. E. Lima\,\orcidlink{0000-0002-9773-710X}}
\email{cleiton.estevao@fisica.ufc.br}
\affiliation{Centro de Matem\'atica, Computa\c c\~ao e Cogni\c c\~ao (CMCC), Universidade Federal do ABC (UFABC), Av. dos Estados 5001, CEP 09210-580, Santo Andr\'e, S\~ao Paulo, Brazil}

\author{A. R. P. Moreira\,\orcidlink{0000-0002-6535-493X}}
\email{allan.moreira@fisica.ufc.br}
\affiliation{Secretaria da Educa\c c\~ao do Cear\'{a} (SEDUC), Coordenadoria
Regional de Desenvolvimento da Educa\c c\~ao (CREDE 9),  Horizonte, Cear\'{a},
62880-384, Brazil.}

\begin{abstract}
We construct a smooth domain wall, supported by a canonical scalar field, in five-dimensional gravity with an entire form factor acting on the deviation of the Ricci scalar from its anti-de Sitter value. The static curvature problem reduces to a solvable P\"oschl-Teller operator, which gives a convergent spectral representation for the full nonlocal source and allows us to reconstruct the scalar potential. We find an analytic range of parameters in which the scalar is real and the tensor kinetic coefficient is positive throughout the bulk. The graviton spectrum consists of one normalizable massless state and a gapless continuum. At fixed wall curvature, the nonlocal correction lowers the effective four-dimensional Planck mass and increases the relative continuum contribution to the static tensor Green function at large distances. The asymptotic vacuum has no extra gravitational scalar pole. On the wall the scalar fluctuations of the metric and the matter field remain coupled, and we derive their equations and identify the boundary data needed to study the timelike spectrum.
\end{abstract}
\maketitle

\section{Introduction}

The use of a fifth dimension to relate gravity and electromagnetism goes back to Kaluza and Klein~\cite{kaluza,klein}. Work on domain walls and gravitational trapping later showed that fields can be localized even when the extra dimension is large or infinite~\cite{rubakov,visser}, and large extra dimensions offered a new interpretation of the hierarchy between the electroweak and four-dimensional Planck scales~\cite{add}. In the Randall-Sundrum models the warp factor itself generates a large mass hierarchy or localizes a massless graviton in a noncompact anti-de Sitter bulk~\cite{rs1,rs2}, and in the compact setting a bulk scalar field can stabilize the interbrane modulus~\cite{gw}. Coupled Einstein-scalar systems then supplied smooth walls with a calculable warp factor and localized graviton~\cite{dfgk,gremm,cekhs,kehagias}. Gauge-invariant perturbation theory and explicit one- and two-field solutions clarified how the spectrum around the wall is related to the matter profile~\cite{giovannini,bfg,bg,kks}. For reviews, see Refs.~\cite{dfm,mk}.

Higher-curvature and torsion terms change the conditions for a regular wall and for localized gravity, as seen with Gauss-Bonnet interactions and their special derivative cancellations~\cite{gb}. In metric $f(R)$ walls the derivative of the gravitational Lagrangian with respect to curvature enters the tensor measure, and purely geometric examples have allowed several perturbation sectors to be studied in detail~\cite{frtensor,frpure}. Torsion and torsional Gauss-Bonnet corrections in teleparallel gravity can change the internal structure of a wall and the localization of fields on it~\cite{ft,fttg}. In both thin and smooth walls, the overlap of the continuum wave functions with the brane controls the corrections to the effective theory~\cite{veras,gt,gkr}.

Local curvature-squared terms improve perturbative power counting but can introduce a massive spin-2 ghost in the usual higher-derivative theory~\cite{stelle}. With nonpolynomial form factors, the analytic structure of the propagator can be chosen independently of a finite derivative expansion~\cite{tomb,siegel,bms,modesto}. Covariant equations for quadratic curvature form factors and explicit pole criteria on Minkowski and (anti-)de Sitter backgrounds are now available~\cite{bgkm,bckm,bkm}, while the initial conditions and degrees of freedom also depend on the definition and domain of the kinetic operator~\cite{cmn,blm}. Nonlocal gravity has been applied to ultrarelativistic sources, nonsingular cosmologies, and modifications at large distances~\cite{fz,kmtm,barvinsky}, and a nonlocal boundary action can arise when a bulk is integrated out~\cite{branch}. Here the form factor belongs to the five-dimensional bulk action from the outset.

A smooth wall poses two related problems. The background curvature varies across the bulk, so the form factor acts on a function with a full spectral profile, and the tensor normalization must then be calculated on the solution sourced by that same operator. We address both for the curvature departure $R-R_\infty$, with a form factor whose scalar trace multiplier is an exponential in the asymptotic vacuum. For our warp factor the static operator is exactly diagonalizable, which gives an exact reconstruction at finite nonlocal length. In the comparison with the Einstein limit, the geometry is held fixed and the reconstructed scalar potential varies with the gravitational coupling. A single analytic heat moment determines the massless tensor residue and the leading coefficient of the continuum correction. As in smooth Einstein walls, the asymptotic metric sets the power of this correction~\cite{cekhs}. We also compare the exact operator with a local curvature-squared term matched at zero eigenvalue, test whether the wall can be deformed at fixed matter potential, and reduce the coupled scalar equations at spacelike momentum.

This work is organized as follows. Section~\ref{s2} discusses the nonlocal gravity with the form factor, the covariant field equations, and the asymptotic vacuum. We construct the wall in Sec.~\ref{s3}, treat tensor perturbations in Sec.~\ref{s4} and vector and scalar perturbations in Sec.~\ref{s5}, and conclude in Sec.~\ref{s6}.

\section{Nonlocal action and field equations}\label{s2}

We derive the field equations before imposing a warped metric, so that the variation retains the normal constraint and the metric dependence of the d'Alembertian. We use the signature $(-,+,+,+,+)$ and the convention $R^A{}_{BCD}=\partial_C\Gamma^A_{DB}-\partial_D\Gamma^A_{CB}+\cdots$, with $c$ and $\hbar$ set to unity. Capital indices run over five coordinates and Greek indices along the four-dimensional slices. The action for gravity and a canonical scalar field is
\begin{align}\label{action}
 S=\int \dd^5x\sqrt{-g}\left\{\frac{M_5^3}{2}\big[R+X\,\mathcal F(\Box)X\big]
-\frac12 g^{AB}\partial_A\phi\partial_B\phi-V(\phi)\right\}.
\end{align}
Here $M_5$ is the five-dimensional Planck mass, $\Box=g^{AB}\nabla_A\nabla_B$, and the combination $X=R-R_\infty$ measures how far the curvature departs from its vacuum value $R_\infty=-20k^2$. The scale $k>0$ fixes the radius $k^{-1}$ of the reference $\AdS_5$ geometry. Two parameters characterize the nonlocal correction: a length $\ell$, which sets its range, and a coefficient $\alpha\geq 0$, which controls its amplitude. For a spectral value $\lambda$ of $\Box$, we choose the form factor
\begin{align}\label{form}
 \mathcal F(\lambda)=\frac{3}{16}\,
 \frac{1-\exp\!\left[\alpha\big(e^{\ell^2(\lambda-5k^2)}-1\big)\right]}
 {\lambda-5k^2}.
\end{align}
The singularity at $\lambda=5k^2$ is removable, with limit $\mathcal F(5k^2)=-3\alpha\ell^2/16$, so $\mathcal F$ is entire. It has dimensions of length squared, and either $\alpha=0$ or $\ell=0$ gives back Einstein gravity with the canonical scalar. For the static problem we use the self-adjoint realization of the weighted Laplacian, whereas at nonzero four-momentum we define the heat kernels first in Euclidean signature. The covariant variation below assumes a common domain on which the heat pairings and integrations by parts exist, and by itself it does not define time evolution for arbitrary Lorentzian data. The pole test in the constant-curvature vacuum uses the analytic continuation of the form factor in its spectral parameter.

On a varying curvature profile, the form factor is conveniently evaluated as a weighted integral of heat operators. Expanding the outer exponential and integrating $e^{v(\lambda-5k^2)}$ from $0$ to $n\ell^2$, we obtain
\begin{align}
 \mathcal F(\Box)&=\int_0^\infty \dd v\,w(v)e^{v\Box}.
 \label{heatform}
\end{align}
The weight is a Poisson sum in which the characteristic function restricts the $n$th term to $0<v<n\ell^2$,
\begin{align}
 w(v)=-\frac{3}{16}e^{-5k^2 v}\sum_{n=1}^{\infty} \frac{e^{-\alpha}\alpha^n}{n!}\,
\mathbf 1_{(0,n\ell^2)}(v).\label{weight}
\end{align}
The overall minus sign makes it nonpositive, and the integral $\int_0^\infty \dd v\, |w(v)|e^{cv}$ is finite for every real $c$ because the Poisson series has all exponential moments. We write $X_v=e^{v\Box}X$ and $W=\mathcal F(\Box)X$. Since $\Box$ is symmetric under integration by parts, varying either factor of $X$ in $X\mathcal F(\Box)X$ contributes the same term $W\delta R$.

There is also a contribution from the metric inside $\Box$ itself. To find it we differentiate the heat equation with respect to the metric and use Duhamel's formula,
\begin{align}\label{duhamel}
 \delta e^{v\Box}=\int_0^v \dd b\,e^{b\Box}(\delta\Box)e^{(v-b)\Box}.
\end{align}
The insertion $\delta\Box$ can occur at any intermediate heat time $b$. For fixed scalars $f$ and $g$ and compactly supported metric variations, integration by parts gives
\begin{align}\label{variationbox}
 \int\sqrt{-g}\, f\,\delta\Box g\,\dd^5x=\int\sqrt{-g}\left[\frac12 g_{AB}\big(\nabla_C f\nabla^C g+f\Box g\big)-\nabla_{(A}f\nabla_{B)}g\right]\delta g^{AB}\,\dd^5x .
\end{align}
This follows from $\int\sqrt{-g}\,f\Box g=-\int\sqrt{-g}\,g^{AB}\partial_A f\partial_B g$, where the variation of the measure on the left produces the $f\Box g$ term on the right of Eq.~\eqref{variationbox}. With the curvature and operator variations combined, the gravitational part of the field equation is
\begin{align}
 \mathcal E_{AB}&=G_{AB}-\frac12 g_{AB}XW
     +2\big(R_{AB}+g_{AB}\Box-\nabla_A\nabla_B\big)W+\mathcal B_{AB}.
\end{align}
The coupling to the scalar stress tensor is fixed by the normalization of the gravitational action, and the metric equation reads
\begin{align}
 \mathcal E_{AB}&=M_5^{-3}T_{AB}.\label{eom}
\end{align}
The term $\mathcal B_{AB}$ comes entirely from varying the d'Alembertian. In this case the scalar functions on either side of $\delta\Box$ in Eq.~\eqref{variationbox} are the heat profiles $X_b$ and $X_{v-b}$, and hence
\begin{align}
\mathcal B_{AB}&=\int_0^\infty \dd v\, w(v)\int_0^v \dd b\,
 \bigg[\frac12 g_{AB}\big(\nabla_C X_b\nabla^C X_{v-b}+X_b\Box X_{v-b}\big)-\nabla_{(A}X_b\nabla_{B)}X_{v-b}\bigg].\label{B}
\end{align}
Varying $\phi$ gives the scalar equation, in which $V_\phi$ is the derivative of the potential,
\begin{align}
 \Box\phi&=V_\phi.\label{matter}
\end{align}
The metric variation of the matter action gives the source in Eq.~\eqref{eom},
\begin{align}
 T_{AB}&=\partial_A\phi\partial_B\phi-g_{AB}\left[\frac12(\nabla\phi)^2+V\right].
\end{align}

To check conservation, we note that the divergence of the integrand in Eq.~\eqref{B} is
$[f\nabla_B(\Box g)-(\Box f)\nabla_B g]/2$ for $f=X_b$ and $g=X_{v-b}$. Because $\partial_b X_b=\Box X_b$ and $\partial_b X_{v-b}=-\Box X_{v-b}$, this is the total derivative $-\partial_b(X_b\nabla_B X_{v-b})/2$, and only the two endpoints of the $b$ integral contribute,
\begin{align}
 \nabla^A\mathcal B_{AB}&=\frac12(X\nabla_B W-W\nabla_B X).
\end{align}
This expression cancels the divergence of the other curvature terms, since $\nabla_B R=\nabla_B X$ and the commutator of covariant derivatives on $\nabla_A W$ supplies the Ricci tensor. The full gravitational tensor therefore satisfies
\begin{align}
 \nabla^A\mathcal E_{AB}&=0.\label{bianchicov}
\end{align}

The reason for choosing the form factor in Eq.~\eqref{form} becomes clear in the reference vacuum. There $\bar R_{AB}=-4k^2\bar g_{AB}$ and $\bar X=0$, while the constant scalar has $V_\phi=0$ and $V=-6M_5^3k^2$. The mixed trace of the linear matter variation is zero, so to first order the trace of Eq.~\eqref{eom} is
\begin{align}
 -\frac32\delta R+2(\bar R+4\bar\Box)\,\mathcal F(\bar\Box)\,\delta R&=0.
\end{align}
For $\bar R=-20k^2$ the factor multiplying $\mathcal F$ cancels the denominator in Eq.~\eqref{form}, and the trace equation becomes
\begin{align}
 -\frac32\exp\!\left[\alpha\big(e^{\ell^2(\bar\Box-5k^2)}-1\big)\right]\delta R&=0.\label{adstrace}
\end{align}
The exponential has no zeros at finite spectral parameter. On the real nonpositive Euclidean spectrum it lies between $e^{-\alpha}$ and $1$, so it has a bounded inverse there. The vacuum metric scalar therefore has no additional pole. At linear order the vacuum tensor satisfies the Einstein equation, and this choice of form factor leaves the vacuum spin-2 kinetic term unchanged at every momentum. The matter scalar still propagates.

\section{Braneworld scenario}\label{s3}

In this section, we construct the braneworld scenario. To achieve this goal, we fix the warp factor of a smooth brane, solve for the scalar field and its potential, and find a range of couplings where the scalar field is real and the tensor kinetic term is positive. We then ask whether the brane can remain flat if the Einstein potential is kept fixed instead.

In proper-distance coordinates, a warped geometry has the metric
\begin{align}
 \dd s^2=e^{2A(y)}\eta_{\mu\nu}\dd x^\mu\dd x^\nu+\dd y^2,\label{warp}
\end{align}
where $y$ is the proper distance along the extra dimension and $A(y)$ is the warp exponent. A prime on a function of $y$ denotes a derivative with respect to proper distance. From $\Gamma^y_{\mu\nu}=-A'g_{\mu\nu}$ and $\Gamma^\mu_{y\nu}=A'\delta^\mu_\nu$ we find the component of the Ricci tensor normal to the brane given by
\begin{align}
 R_{yy}&=-4(A''+A'^2).
\end{align}
By four-dimensional Poincar\'e symmetry the tangential components are proportional to the induced metric,
\begin{align}
 R_{\mu\nu}&=-(A''+4A'^2)g_{\mu\nu}.
\end{align}
The trace collects four equal tangential contributions and the normal one,
\begin{align}
 R&=-8A''-20A'^2.
\end{align}
This curvature depends only on $y$. For any scalar with the same dependence, the volume element $\sqrt{-g}=e^{4A}$ puts the d'Alembertian in the form
\begin{align}
 \Box f(y)&=e^{-4A}\big(e^{4A} f'\big)'.\label{warpgeometry}
\end{align}
We take $\phi=\phi(y)$ and choose a warp exponent that is even about the brane center,
\begin{align}
 A(y)=-\log\!\cosh(ky).
\end{align}
In terms of $u=ky$ and $s(u)=\sech^2u$, this gives $A''=-k^2s$ and $X=28k^2s$, so the curvature scalar varies from $8k^2$ at the core to $-20k^2$ at infinity. As a check on regularity, $R_{ABCD}R^{ABCD}=24A'^4+16(A''+A'^2)^2$ is finite at every finite $y$ and tends to $40k^4$ at each end. Both ends approach locally anti-de Sitter geometry.

We measure distances in units of $k^{-1}$ and write $L=k^{-2}\Box$. In the coordinate $u$, Eq.~\eqref{warpgeometry} reads $L=\partial_u^2-4\tanh u\,\partial_u$, with measure $s^2\dd u$ because $e^{4A}=s^2$. Multiplication by $s$ maps this weighted space unitarily to $L^2(\mathbb R,\dd u)$, and there the operator $\mathcal H=-sLs^{-1}$ takes the P\"oschl-Teller form
\begin{align}
 \mathcal H&=-\partial_u^2+4-6s.\label{PT}
\end{align}
The potential is smooth and bounded, which fixes the self-adjoint realization on the line. To find the spectrum we introduce $D_j=\partial_u+j\tanh u$, for which $\mathcal H=D_2^\dagger D_2$ and $D_jD_j^\dagger=D_{j-1}^\dagger D_{j-1}+2j-1$. In particular, $D_2^\dagger D_1^\dagger$ intertwines the free operator $-\partial_u^2+4$ with $\mathcal H$. The bound states lie at eigenvalues $0$ and $3$, with normalized functions $\sqrt{3}s/2$ and $\sqrt{3/2}\,\sech u\tanh u$. The second of these is odd and has zero overlap with $sX$. For each $p\in\mathbb R$, the two intertwiners map a free plane wave to the continuum mode
\begin{align}
 \chi_p(u)&=\frac{e^{ipu}\big(2-3s-p^2-3ip\tanh u\big)}{\sqrt{2\pi(p^2+1)(p^2+4)}}.\label{ptmodes}
\end{align}
The denominator ensures delta normalization. Since the intertwiners preserve the free eigenvalue, $\mathcal H\chi_p=(4+p^2)\chi_p$.

\begin{figure}[tbp]
 \centering
 \subfloat[Warp factor and curvature\label{fig:wall-geometry}]{%
  \includegraphics[width=0.49\linewidth]{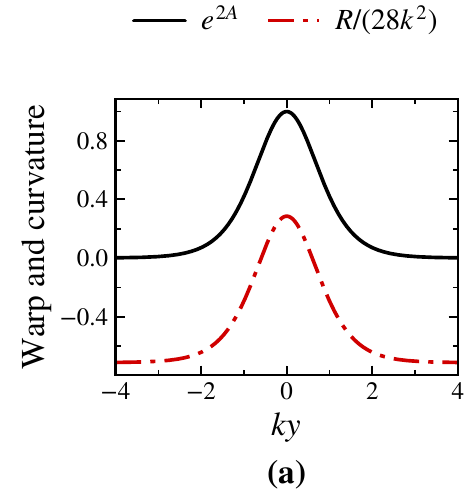}}\hfill
 \subfloat[Heat evolution\label{fig:heat-flow}]{%
  \includegraphics[width=0.49\linewidth]{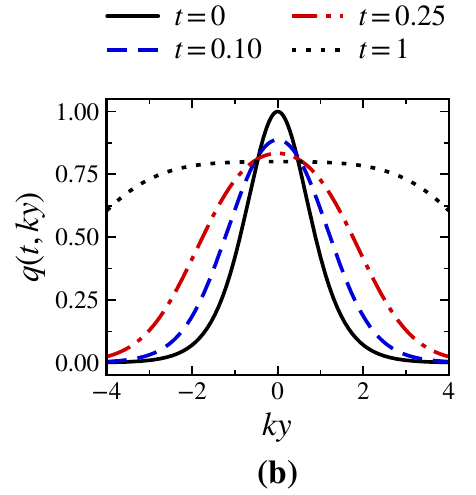}}
 \caption{Background geometry and heat evolution of the curvature departure. The heat parameter $t=k^2v$ is dimensionless and $X_v/(28k^2)=q(t,ky)$. The profile broadens as its central value decreases toward $4/5$, and it is even in $y$ at every heat time.}
 \label{fig:heat}
\end{figure}

We write $X_v=28k^2\,q(k^2v,u)$ with $q(t,u)=e^{tL}s(u)$. Multiplication by $s$ turns the initial profile into $s^2$, whose projection onto the normalized zero mode is $4s/5$. Dividing by $s$ leaves the constant $4/5$. The continuum contribution requires $J_4(p)=\int_{\mathbb R}\dd u\,e^{-ipu}s^2$. The substitution $r=(1+\tanh u)/2$ reduces this Fourier integral to an Euler beta integral, with the result
\begin{align}
 J_4(p)&=\frac{\pi p(p^2+4)}{6\sinh(\pi p/2)}.
\end{align}
In the projection onto $\chi_p$, the term containing $\tanh u$ is integrated by parts using $\partial_u(s^2)=-4\tanh u\,s^2$, and the transform $J_6$ of $s^3$ satisfies $J_6/J_4=(p^2+16)/20$. The overlap then reduces to
\begin{align}
 \langle\chi_p,s^2\rangle&=-\frac{2(p^2+1)J_4(p)}{5\sqrt{2\pi(p^2+1)(p^2+4)}}.\label{overlap}
\end{align}
Each continuum mode decays in heat time at a rate $4+p^2$, whereas the zero mode stays constant. Combining the contributions at $p$ and $-p$, we write the heat profile in the original weighted space as
\begin{align}
 q(t,u)&=\frac45-\frac{1}{15s}\int_0^\infty\dd p\,
       \frac{p\,e^{-(4+p^2)t}}{\sinh(\pi p/2)}\big[(2-3s-p^2)\cos(pu)+3p\tanh u\sin(pu)\big].\label{heat_profile}
\end{align}
The profile starts from $q(0,u)=s(u)$ and approaches $4/5$ at fixed $u$ as $t\to\infty$, although at any fixed finite heat time it decays at spatial infinity. Averaging over heat time with the weight $w(v)$ gives $W$ directly. The factor $e^{-(4+p^2)t}$ in the integral is replaced by $\mathcal F[-k^2(4+p^2)]$, the constant $4/5$ is multiplied by $\mathcal F(0)$, and the result is multiplied by $28k^2$, so that the entire curvature continuum is retained. Fig. \ref{fig:heat} shows the evolution of the curvature profile.

At large $u$ the constant and continuum terms in Eq.~\eqref{heat_profile} nearly cancel. We therefore write the continuum contribution as a full-line Fourier integral with prefactor $-1/(30s)$ and, for $u>2$, shift the contour to $\operatorname{Im}p=3.6$. The only pole crossed is at $p=2i$, and its contribution, $24s$ before multiplication by the prefactor, cancels the constant $4/5$. The benchmark solutions use the same contour for the form-factor integral and its spatial derivatives. An independent Crank-Nicolson evolution with $\Delta u=1/150$ and $\Delta t=1/20000$ agrees with the spectral result on $0\leq u\leq4$ to within $3.6\times10^{-6}$ at $t=0.10$, $0.25$, and $0.30$.

In unit lapse the independent equations are the normal equation and the diagonal slice equation, and for the latter we define $\mathcal E_\parallel$ by $\mathcal E_{\mu\nu}=g_{\mu\nu}\mathcal E_\parallel$. Two integrals enter through $\mathcal B_{AB}$. The first pairs the normal derivatives of the two heat profiles,
\begin{align}
 I&=\int_0^\infty\dd v\,w(v)\int_0^v\dd b\,X_b' X_{v-b}'.
\end{align}
The second contains the d'Alembertian acting on one profile,
\begin{align}
 J&=\int_0^\infty\dd v\,w(v)\int_0^v\dd b\,X_b\Box X_{v-b}.\label{IJ}
\end{align}
In the normal component of Eq.~\eqref{B} the gradient term enters with a minus sign and $\mathcal B_{yy}=(J-I)/2$. The two second derivatives of $W$ cancel in this component, leaving
\begin{align}
 \mathcal E_{yy}&=6A'^2-\frac12 XW-8(A''+A'^2)W+8A'W'+\frac{J-I}{2}.\label{eyy}
\end{align}
Along the slices, on the other hand, $\mathcal B_\parallel=(J+I)/2$ and $\nabla_\mu\nabla_\nu W=A'W'g_{\mu\nu}$, and the tangential equation retains a term in $W''$,
\begin{align}
 \mathcal E_\parallel&=3A''+6A'^2-\frac12 XW-2(A''+4A'^2)W+2W''+6A'W'+\frac{J+I}{2}.\label{epar}
\end{align}
The matter components are $T_{yy}=\phi'^2/2-V$ and $T_\parallel=-\phi'^2/2-V$, so the potential cancels when the tangential equation is subtracted from the normal one. With $P(y)=1+2W(y)$, the squared scalar gradient is
\begin{align}
 \frac{\phi'^2}{M_5^3}&=-3A''P+2A'W'-2W''-I.\label{kinetic}
\end{align}
In the sum of the two equations it is the kinetic terms that cancel, and this determines the potential along the solution,
\begin{align}
 \frac{V(\phi(y))}{M_5^3}=-\frac32 A''-6A'^2+\frac12 XW+(5A''+8A'^2)W -W''-7A'W'-\frac12 J.\label{V}
\end{align}
The variation of $\Box$ thus contributes to the kinetic source through $I$ and to the scalar potential through $J$. That the reconstructed field obeys Eq.~\eqref{matter} can be checked with the Bianchi identity in the form $\mathcal E_{yy}'+4A'(\mathcal E_{yy}-\mathcal E_\parallel)=0$, which gives $\phi'(\phi''+4A'\phi'-V_\phi)=0$ once the reconstructed matter is inserted. When the right side of Eq.~\eqref{kinetic} is positive at finite $y$, we take the increasing branch
\begin{align}\label{phiint}
 \phi(y)=\int_0^y\dd Y\,\sqrt{M_5^3\big[\mathcal E_{yy}(Y)-\mathcal E_\parallel(Y)\big]}.
\end{align}
The field is odd and strictly increasing at finite $y$, so the even function in Eq.~\eqref{V} defines a single-valued even potential on the interval covered by the kink, and the scalar equation holds throughout the wall. Each choice of couplings fixes its own potential on that interval.

Positivity on the whole line can be proved with elementary bounds on the heat equation. Since $Ls=12s-14s^2$, comparison with $e^{12t}s$ and with zero gives $0\leq q\leq e^{12t}s$. The first derivative obeys $(\partial_t-L+4s)q_u=0$. It starts nonpositive on $u>0$ and vanishes at $u=0$, so it stays nonpositive on the half-line. Comparison with $2e^{12t}s$ then gives 
\begin{align}
 |q_u|&\leq 2e^{12t}s.\label{heatbounds}
\end{align}
The equation for the second derivative acquires a source, $(\partial_t-L+8s)q_{uu}=8s\tanh u\,q_u$, which is controlled by the first derivative bound and leads to $|q_{uu}|\leq 4e^{12t}s$. The initial bounds follow from $s_u=-2s\tanh u$ and $s_{uu}=4s-6s^2$. As for the evolution, the magnitude of the source is at most $16e^{12t}s^2$, while the function $4e^{12t}s$ satisfies $(\partial_t-L+8s)(4e^{12t}s)=88e^{12t}s^2$. This proves the comparison for both signs of $q_{uu}$.

Since $q$ is nonnegative and $w(v)$ is nonpositive, $W\leq0$. The two derivatives in the integrand of $I$ have the same sign at fixed $y$, so $I\leq0$ as well. We set $\tau=k^2\ell^2$. When the common factor $e^{12t}$ in the bounds is integrated against the heat weight, it introduces the dimensionless coefficient $C=-28k^2\mathcal F(12k^2)$, and from Eq.~\eqref{form} we find
\begin{align}
 C&=\frac34\left[\exp\!\big(\alpha(e^{7\tau}-1)\big)-1\right].\label{C}
\end{align}
Through Eq.~\eqref{heatform} the bounds on the heat profile and its derivatives carry over to $W$, giving $|W|\leq Cs$, $|W'|\leq 2kCs$, and $|W''|\leq 4k^2 Cs$. Because $W'\geq0$ for $y>0$, the minimum of $P$ is at the core. The lower bound on the tensor kinetic coefficient follows directly from $P=1+2W$,
\begin{align}
 P&\geq 1-2Cs.
\end{align}
In Eq.~\eqref{kinetic} the term $-I$ is nonnegative. Dropping it and using the derivative bounds, we get
\begin{align}
 \frac{\phi'^2}{M_5^3 k^2 s}&\geq 3-18C.
\end{align}
The right-hand side is positive for $C<1/6$, and since $s\leq1$ the same restriction ensures $P>0$. With Eq.~\eqref{C}, this sufficient condition can be expressed in terms of the two couplings,
\begin{align}\label{exist}
 \alpha(e^{7\tau}-1)<\log(11/9).
\end{align}
The coefficient $18C$ comes from bounding the contributions of $P-1$, $2A'W'$, and $-2W''$ by $6Cs$, $4C$, and $8C$, respectively, after division by $k^2s$. The bound holds uniformly in $y$. Throughout this range the matter satisfies $T_{AB}n^An^B=\phi'^2(n^y)^2\geq0$ for each null vector $n^A$. The approach of the solution to each vacuum follows from Duhamel's formula applied to the identity for $Ls$,
\begin{align}\label{heat_tail}
 q(t,u)=e^{12t}s-14\int_0^t\dd a\,e^{12a}e^{(t-a)L}s^2 .
\end{align}
At fixed $t$ the remainder is $O(s^2)$, because $Ls^2=32s^2-36s^3$ and $0\leq e^{tL}s^2\leq e^{32t}s^2$. The differentiated heat equation shows that its first two derivatives are also $O(s^2)$, with bounds that grow at most exponentially in $t$, and the higher derivatives needed for the scalar vacuum expansion follow from further differentiation. The exponential moments of $w(v)$ keep the integrated remainder of order $s^2$, and for $W$ we find the asymptotic form
\begin{align}
 W&=-Cs+O(s^2).\label{Wtails}
\end{align}
Both factors in each of the integrals $I$ and $J$ decay at least as fast as $s$, and $I/k^2$ and $J/k^2$ are both $O(s^2)$. The leading correction to the scalar gradient therefore comes from $W$ and its derivatives in Eq.~\eqref{kinetic},
\begin{align}
 \frac{\phi'^2}{M_5^3 k^2}&=(3+4C)s+O(s^2).\label{matterasympt}
\end{align}
Substituting into Eq.~\eqref{V}, we see how the potential approaches the common vacuum energy,
\begin{align}
 \frac{V}{M_5^3 k^2}&=-6+\frac52(3+4C)s+O(s^2).
\end{align}
The field approaches the positive vacuum on the right as $(\phi_+-\phi(y))/M_5^{3/2}=\sqrt{3+4C}\,\sqrt{s}+O(s^{3/2})$, and $\phi_-=-\phi_+$. Eliminating $s$ between the field and potential expansions gives $V(\phi_\pm)=-6M_5^3k^2$, $V_\phi(\phi_\pm)=0$, and $V_{\phi\phi}(\phi_\pm)=5k^2$. The kink thus interpolates between two equal-energy vacua. In an orthonormal frame the matter energy density is $\rho=\phi'^2/2+V$, which the tangential equation identifies with $-M_5^3\mathcal E_\parallel$. Measured relative to the vacuum, this density decays as $3M_5^3 k^2(3+4C)s$ at either end.

In the Einstein limit $W$, $I$, and $J$ all vanish, and the increasing solution of Eq.~\eqref{kinetic} with $\phi(0)=0$ is
\begin{align}
 \phi(y)&=\sqrt{3M_5^3}\,\arcsin(\tanh ky).
\end{align}
Eliminating $y$ from Eq.~\eqref{V} with this profile, we recover the Einstein potential
\begin{align}
 V(\phi)&=M_5^3k^2\left[-6+\frac{15}{2}\cos^2\!\left(\frac{\phi}{\sqrt{3M_5^3}}\right)\right].\label{grlimit}
\end{align}
The order at which derivatives of the curvature first enter can be read off by expanding Eq.~\eqref{form} at small $\ell$,
\begin{align}\label{Fexpand}
 \mathcal F(\Box)=-\frac{3}{16}\alpha\ell^2
  -\frac{3}{32}\alpha(1+\alpha)\ell^4(\Box-5k^2)+O(\ell^6).
\end{align}
Each displayed coefficient acts on the smooth background curvature, but the expansion holds at fixed spectral parameter and is not uniform over the unbounded spectrum. The metric variation of $\Box$ first contributes at order $\ell^4$. All finite-length results below use the exact form factor.

We evaluate the matter profiles at $\tau=0.10$ and $\alpha=0,\,0.08,\,0.16$, three choices that satisfy Eq.~\eqref{exist}, using dimensionless coordinates and the field normalized by $M_5^{3/2}$. The spectral integral obtained from Eq.~\eqref{heat_profile} gives $W$, and the same heat profile supplies both factors in $I$ and $J$, with its first two spatial derivatives taken under the continuum integral over $p\geq0$. The heat weight is smooth within each interval $j\tau<t<(j+1)\tau$, where $w(t/k^2)=-(3/16)e^{-5t}\Pr(n>j)$ and $n$ is a Poisson variable of mean $\alpha$. At the benchmark couplings we therefore compute $I$ and $J$ by Gauss-Legendre quadrature on the first ten intervals and on $0<b/v<1$, with $\Pr(n>10)<4\times10^{-17}$ at $\alpha=0.16$. Extending the integration to fourteen intervals and refining both quadratures changed $I/k^2$ and $J/k^2$ by less than $3\times10^{-12}$ on a grid of 301 points in $0\leq u\leq7$.

\begin{figure}[tbp]
 \centering
 \includegraphics[width=0.98\linewidth]{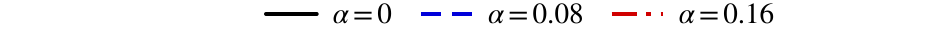}\par
 \subfloat[Scalar profile\label{fig:scalar-profile}]{%
  \includegraphics[width=0.49\linewidth]{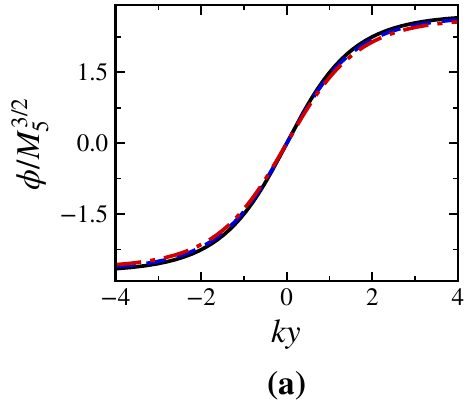}}\hfill
 \subfloat[Reconstructed potential\label{fig:scalar-potential}]{%
  \includegraphics[width=0.49\linewidth]{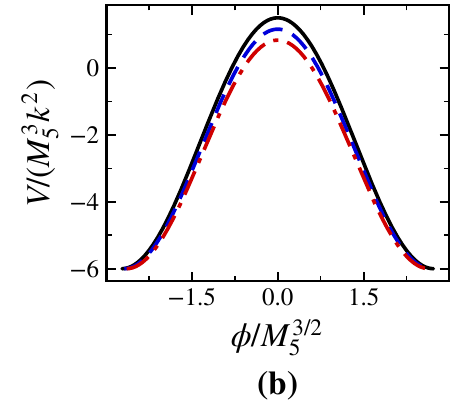}}\par
 \subfloat[Squared scalar gradient\label{fig:scalar-gradient}]{%
  \includegraphics[width=0.49\linewidth]{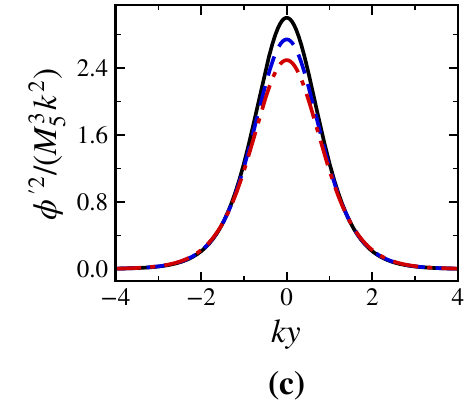}}\hfill
 \subfloat[Vacuum-subtracted energy density\label{fig:matter-density}]{%
  \includegraphics[width=0.49\linewidth]{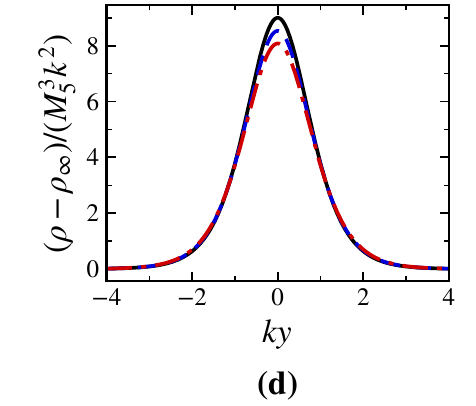}}
 \caption{Matter profiles at $\tau=0.10$. Each scalar potential curve covers the range sampled by its kink. Here $\rho_\infty=-6M_5^3k^2$.}
 \label{fig:matter}
\end{figure}

Figure~\ref{fig:matter} shows the monotone kinks, their potentials, the squared scalar gradient, and the vacuum-subtracted energy density, which has a single peak at the core in each case. Over this range of couplings, increasing $\alpha$ reduces the field excursion and the central energy density, while the common vacuum energy stays fixed by $k$. The heat profiles have zero first derivative at the center, so $I(0)=0$, and the change in central kinetic density comes from $P(0)$ and $W''(0)$ in Eq.~\eqref{kinetic}.

\begin{figure}[tbp]
 \centering
 \includegraphics[width=0.98\linewidth]{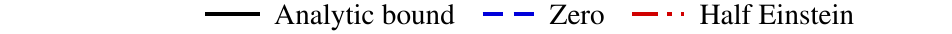}\par
 \subfloat[Kinetic coefficient at the core\label{fig:positivity-tensor}]{%
  \includegraphics[width=0.49\linewidth]{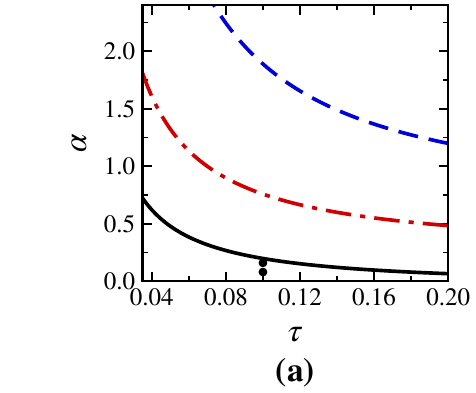}}\hfill
 \subfloat[Minimum normalized scalar gradient\label{fig:positivity-scalar}]{%
  \includegraphics[width=0.49\linewidth]{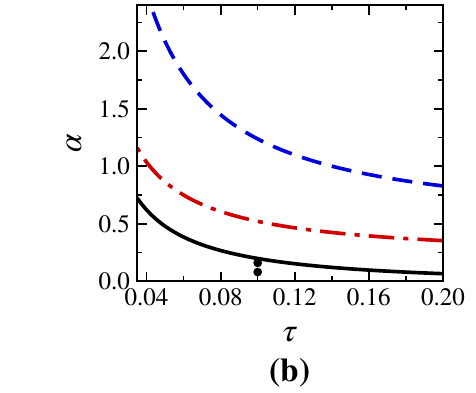}}
 \caption{Background conditions in the $(\tau,\alpha)$ plane. The region below the black line satisfies the sufficient bound in Eq.~\eqref{exist}. The blue contours show $P(0)=0$ and the numerical zero of the normalized scalar gradient, with the positive side below each of them. The red contours show half of the corresponding Einstein value, $1/2$ and $3/2$. Where the kinetic source in Eq.~\eqref{kinetic} is negative, it no longer represents the square of a real field gradient. The two dots show the nonzero couplings used in the wall profiles.}
 \label{fig:positivity}
\end{figure}

Figure~\ref{fig:positivity} extends the background comparison to a wider region of parameters. Since $W'\geq0$ for $y>0$, the tensor condition is equivalent to $P(0)>0$. For the scalar we monitor the minimum of $\phi'^2/(M_5^3 k^2 s)$, a ratio that tends to $3+4C$ by Eq.~\eqref{matterasympt}. Omitting the nonnegative term $-I$ in Eq.~\eqref{kinetic} gives a lower bound that is exact at the core, where $I(0)=0$. On a $67\times97$ grid in $(\tau,\alpha)$ covering $[0.035,0.20]\times[0,2.4]$, with 361 points on $0\leq u\leq10$, the minimum of this bound was at the core in every case, even after including the asymptotic value. A check with 1001 points out to $u=14$ and denser quadrature gave the same result at the couplings tested. At $\tau=0.10$ the scalar contour crosses zero at $\alpha\simeq1.2375$ and $P(0)$ at $\alpha\simeq1.8895$, whereas the uniform analytic criterion gives $\alpha<\log(11/9)/(e^{0.7}-1)\simeq0.197948$. Beyond this sufficient bound the contours are a numerical test of the background, and the branch studied here lies below both.

So far the potential has been reconstructed for each coupling. We now hold the potential in Eq.~\eqref{grlimit} fixed and test for a flat deformation of its Einstein wall. In the dimensionless coordinate $u$, we expand $A=A_{\rm E}+\alpha a+O(\alpha^2)$ and $\varphi=\varphi_{\rm E}+\alpha\eta+O(\alpha^2)$, with $\varphi=\phi/M_5^{3/2}$, while the reference scale $k$ and the background lapse are held fixed. In this calculation $g=A_{{\rm E},u}$ and $h=\varphi_{{\rm E},u}$. Let $S_y$ and $S_\parallel$ be the coefficients of $\alpha$ in $(\mathcal E_{yy}-G_{yy})/k^2$ and $(\mathcal E_\parallel-G_\parallel)/k^2$, evaluated on the Einstein profiles. To identify the tuning that flat slices require, we also allow a first-order change $\alpha\,\delta v(\varphi)$ in $V/(M_5^3 k^2)$. The normal equation at first order in $\alpha$ is
\begin{align}
 12g\,a_u+S_y&=h\,\eta_u-(h_u+4gh)\eta-\delta v(\varphi_{\rm E}).
\end{align}
Here $h_u+4gh$ is the derivative of the dimensionless Einstein potential with respect to $\varphi$. The potential variation cancels in the difference of the normal and slice equations, leaving
\begin{align}
 -3a_{uu}+S_y-S_\parallel&=2h\,\eta_u.\label{fixedwallmetric}
\end{align}
In terms of the combination $H=-3a_u-h\eta$, the two equations take a form that can be integrated across the brane,
\begin{align}
 (s^2 H)_u &= s^2\big[S_\parallel+\delta v(\varphi_{\rm E})\big].
 \label{fixedwallintegral}
\end{align}
For regular perturbations that retain the two asymptotic vacua, $s^2 H$ vanishes at each end, so the integral of the right-hand side must vanish too.

The contribution from $S_\parallel$ can be evaluated directly from the first-order nonlocal action on the Einstein wall. On this background the dimensionless curvature $x=X/k^2$ is $28s$, and the coefficient of $\alpha$ in $k^2\mathcal F(k^2L)$ is $f_1(L)=-(3/16)\int_0^\tau\dd t\,e^{-5t}e^{tL}$. A constant shift of $A_{\rm E}$ leaves $x$ and $L$ fixed, and the volume factor multiplies the action by $e^{4\delta A}$. In the metric variation the same shift is $\delta g^{\mu\nu}=-2g^{\mu\nu}\delta A$, so the slice equation gives
\begin{align}
 \int_{\mathbb R}\dd u\,s^2S_\parallel&=-\frac12\langle x,f_1(L)x\rangle_{s^2}.
\end{align}
Because $L$ is self-adjoint, half of the heat evolution can be placed on each factor of $x$. The resulting squared norm fixes the sign of the integral,
\begin{align}
 \int_{\mathbb R}\dd u\,s^2S_\parallel&=\frac{3}{32}\int_0^\tau\dd t\,e^{-5t}\big\|e^{tL/2}x\big\|_{s^2}^2.\label{fixedwallobstruction}
\end{align}
The inner product uses the weight $s^2$. For $\tau>0$ the heat profile is nonzero and the integral is strictly positive, so the fixed Einstein potential admits no regular first-order flat deformation with these boundary conditions. At $\tau=0.10$ the integral in Eq.~\eqref{fixedwallobstruction} equals $5.20314992$.

A flat deformation becomes possible at this order if the potential is adjusted. As an explicit example we take $\delta v(\varphi)=d\cos^2(\varphi/\sqrt{3})$, which changes the height of the central barrier but preserves the positions and energies of both vacua. Along the Einstein profile $\delta v=d s$, and the integral in Eq.~\eqref{fixedwallintegral} vanishes only if the barrier height changes by
\begin{align}
 d=-\frac{15}{16}\int_{\mathbb R}\dd u\,s^2 S_\parallel .
 \label{fixedwallretune}
\end{align}
Since $\int_{\mathbb R}s^3\dd u=16/15$, this choice cancels the integrated source. We center the solution by setting $\eta(0)=0$ and $a(0)=0$ and integrate Eq.~\eqref{fixedwallintegral} from the center to obtain
\begin{align}
 H(u)&=s^{-2}(u)\int_0^u\dd U\,s^2(U)[S_\parallel(U)+d s(U)].
\end{align}
The normal constraint now determines the scalar deformation through
\begin{align}
 \left(\frac{\eta}{h}\right)_u&=\frac{S_y+d s-4gH}{h^2}.
\end{align}
With $\eta$ known, the derivative of the warp correction follows from the definition of $H$,
\begin{align}
 a_u&=-\frac{H+h\eta}{3}.\label{fixedwallsolution}
\end{align}
Both $\eta$ and $a_u$ decay at the two ends. Indeed, the tuned source is even and $O(s)$, and it follows that $H=O(s)$ and $\eta/h=O(1+|u|)$. At $\tau=0.10$ we obtain $d=-4.87795305$, $\eta_u(0)=-1.27679800$, and $a_{uu}(0)=0.37559990$. This value of $d$ is specific to the assumed shape of the potential change, whereas Eq.~\eqref{fixedwallobstruction} gives the integrated adjustment required for any regular first-order retuning.

\section{Tensor perturbations}\label{s4}

Having constructed the thick brane in nonlocal gravity, we now derive the quadratic action for tensor perturbations. The normalization of its massless mode gives the four-dimensional Planck mass and the leading continuum correction to the static tensor Green function. For the tensor perturbation we take $g_{yy}=1$, $g_{y\mu}=0$, and $g_{\mu\nu}=e^{2A}(\eta e^h)_{\mu\nu}$ with $\partial^\mu h_{\mu\nu}=0$ and $h^\mu{}_{\mu}=0$. The exponential parameterization preserves the volume element, and for every scalar $f(y)$ the operator $\Box f=e^{-4A}(e^{4A}f')'$ also stays fixed along this metric path. Since the first curvature variation vanishes in the tensor sector, the curvature correction at second order is, after integration, $2W R^{(2)}$. The matter terms on this path have a fixed determinant and inverse normal metric.

For a unit normal the curvature splits as $R=R[g_{\mu\nu}]-2K'-K^2-K^\mu{}_{\nu}K^\nu{}_{\mu}$, where $K^\mu{}_{\nu}=\frac12 g^{\mu\lambda}\partial_y g_{\lambda\nu}$. On the tensor path $K=4A'$ holds exactly, while $K^\mu{}_{\nu}K^\nu{}_{\mu}=4A'^2+\frac14 h'_{\mu\nu}h'^{\mu\nu}+O(h^3)$. The integrated quadratic curvature of each flat slice is $-e^{-2A}\partial_\lambda h_{\mu\nu}\partial^\lambda h^{\mu\nu}/4$, up to a slice surface term. Putting these together, we find the full on-shell quadratic action
\begin{align}\label{tensoract}
 S_T^{(2)}=-\frac{M_5^3}{8}\int\dd^4x\,\dd y\, P(y)
 \left[e^{4A} h'_{\mu\nu}h'^{\mu\nu}
           +e^{2A}\partial_\lambda h_{\mu\nu}\partial^\lambda h^{\mu\nu}\right].
\end{align}
Tensor indices are contracted here with $\eta_{\mu\nu}$, and the time-derivative term is positive wherever $P>0$. Nonlocality enters this tensor action through the background function $P$, and no approximation in $\ell$ is involved in Eq.~\eqref{tensoract}.

To separate the four-dimensional dependence we write $h_{\mu\nu}=\widehat h_{\mu\nu}(x)f_m(y)$ with $\Box_4\widehat h_{\mu\nu}=m^2\widehat h_{\mu\nu}$. The profile in the extra dimension then obeys the Sturm-Liouville equation that follows from Eq.~\eqref{tensoract},
\begin{align}\label{SL}
 -\big(e^{4A}P f_m'\big)'=m^2e^{2A}P f_m .
\end{align}
The weight $e^{2A}P$ on the right determines the norm of $f_m$. The usual Schr\"odinger form is obtained with the conformal distance $\dd z=e^{-A}\dd y$, for which $z=k^{-1}\sinh(ky)$ and $e^A=(1+k^2z^2)^{-1/2}$. If we define $\Omega=e^{3A/2}\sqrt{P}$, the rescaling $\psi_m=\Omega f_m$ absorbs the weight in the norm and removes the first derivative from the mode equation, so that
\begin{align}
 \left[-\partial_z^2+U_T(z)\right]\psi_m&=m^2\psi_m.\label{schrodinger}
\end{align}
The warp factor and the kinetic coefficient enter the potential through the same function $\Omega$,
\begin{align}
 U_T(z)&=\frac{\partial_z^2\Omega}{\Omega}.
\end{align}
The tensor operator can be factorized with $Q=\partial_z-\partial_z\log\Omega$, a first-order operator that annihilates $\Omega$. With the adjoint defined in the measure $\dd z$,
\begin{align}
 -\partial_z^2+U_T&=Q^\dagger Q.\label{factor}
\end{align}
In the existence range of Eq.~\eqref{exist} the potential is regular, and the factorization on the square-integrable domain excludes negative $m^2$. The solution of $Q\psi_0=0$ with unit norm is
\begin{align}
 \psi_0(z)&=\frac{\Omega(z)}{\sqrt{\mathcal I}}.
\end{align}
Here $\mathcal I=\int_{\mathbb R}\dd z\,\Omega^2$, which can be written in terms of the background fields by returning to the proper distance $y$,
\begin{align}
 \mathcal I&=\int_{\mathbb R}\dd y\,e^{2A}P.\label{zero}
\end{align}
As $|z|\to\infty$, Eq.~\eqref{Wtails} gives $\Omega=k^{-3/2}|z|^{-3/2}[1+O((kz)^{-2})]$ and $U_T=15/(4z^2)+O(k^{-2}z^{-4})$, and the zero mode is square-integrable. The independent zero-energy solution $\Omega\int^z\dd z'/\Omega^2(z')$ grows as $|z|^{5/2}$ and is excluded. Because the potential is smooth and integrable, the continuum starts at zero, and its solutions oscillate asymptotically with constant amplitude, which excludes a square-integrable positive-energy state. The spectrum therefore consists of one threshold bound state and a gapless continuum. In the Einstein limit $P$ reduces to unity, and the potential becomes
\begin{align}
 U_T^{\mathrm{E}}(z)&=\frac{k^2\big[(15/4)k^2z^2-3/2\big]}{(1+k^2z^2)^2}.\label{GRtensor}
\end{align}
The corresponding normalization, the integral of $\sech^2(ky)$ over the extra dimension, is $\mathcal I_{\mathrm E}=2/k$.

For the massless graviton, $\psi_0$ is proportional to $\Omega$, so $f_0$ is constant. Setting $f_0=1$ in Eq.~\eqref{tensoract} and integrating the four-dimensional kinetic term over $y$ identifies the effective Planck mass, $M_4^2=M_5^3\mathcal I$. The term linear in the slice curvature $R_4$ gives the same coefficient. In $R=\bar R+e^{-2A}R_4$, the function $e^{-2A}=s^{-1}$ lies outside $L^2(s^2\dd u)$, so we first multiply $s^{-1}$ by a smooth cutoff of compact support. Self-adjointness then moves $\mathcal F$ onto the background $X$ in the cross term, and the cutoff can be removed because $e^{2A}W$ is integrable, leaving the weight $e^{2A}(1+2W)$. This argument concerns only the coefficient linear in $R_4$. For $\alpha,\ell>0$ in the range of Eq.~\eqref{exist}, $0<P<1$ at finite $y$, and therefore $M_4^2<2M_5^3/k$.

For this warp factor $\mathcal I$ can be evaluated exactly. Because $e^{2A}=s$ in Eq.~\eqref{zero}, the only heat integral we need is the moment $\int s q\,\dd u$. The static operator satisfies $L(s^{-1})=6-4s^{-1}$, and heat conservation in the weighted measure gives $\int s^2q(t,u)\,\dd u=16/15$. The decay of $q$ and the bound on $q_u$ in Eq.~\eqref{heatbounds} make the boundary terms vanish even for the test function $s^{-1}$. Hence $\partial_t\int s q\,\dd u=32/5-4\int s q\,\dd u$, and with the initial value $4/3$ the solution is $\int s q\,\dd u=8/5-(4/15)e^{-4t}$. Integrating this moment against $w(v)$ as in Eq.~\eqref{heatform}, we obtain
\begin{align}
 k\mathcal I&=2+56k^2\left[\frac85\mathcal F(0)-\frac4{15}\mathcal F(-4k^2)\right].
\end{align}
The constant part of the moment samples $\mathcal F(0)$ and the decaying part samples $\mathcal F(-4k^2)$. This second contribution will distinguish the nonlocal model from a local term matched at zero eigenvalue. Expanding both values with Eq.~\eqref{Fexpand}, we obtain
\begin{align}\label{planckExpansion}
 k\mathcal I=2-14\alpha\tau+\frac{147}{5}\alpha(1+\alpha)\tau^2+O(\tau^3).
\end{align}
The same coefficients follow directly from Eq.~\eqref{zero} using $\Box s=k^2(12s-14s^2)$ and the integrals $\int s\,\dd u=2$, $\int s^2\,\dd u=4/3$, and $\int s^3\,\dd u=16/15$. The exact integral and the expansion both refer to the same background curvature $k$.

\begin{figure}[tbp]
 \centering
 \includegraphics[width=0.98\linewidth]{coupling_legend.pdf}\par
 \subfloat[Tensor potential\label{fig:tensor-potential}]{%
  \includegraphics[width=0.49\linewidth]{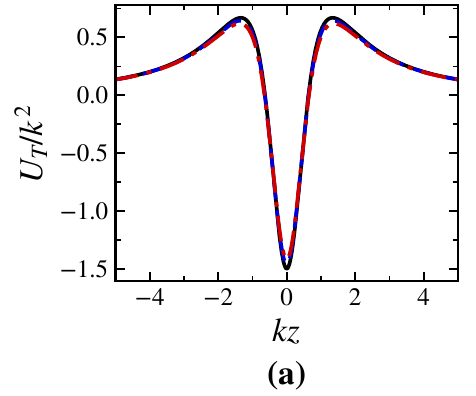}}\hfill
 \subfloat[Massless-mode density\label{fig:tensor-zero-mode}]{%
  \includegraphics[width=0.49\linewidth]{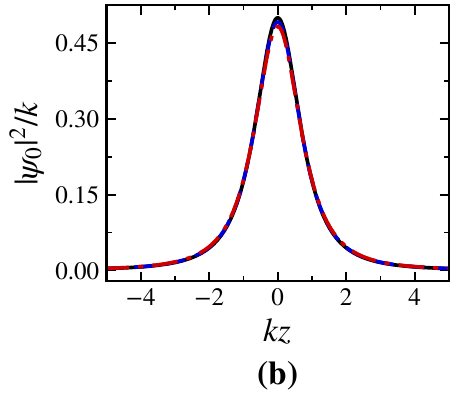}}
 \caption{Tensor localization in the conformal coordinate $z$. The densities are normalized to unity in the conformal measure $\dd z$. All three potentials share the $15/(4z^2)$ asymptotic tail.}
 \label{fig:tensor}
\end{figure}

The effect of $P$ on the tensor potential and on the zero-mode density is shown in Fig.~\ref{fig:tensor} for the three couplings used in Fig.~\ref{fig:matter}. The central potential $U_T(0)/k^2$ changes from $-1.50000$ at $\alpha=0$ to $-1.41695$ at $\alpha=0.16$.

We turn next to the leading long-distance tensor response. Consider a transverse-traceless source and observation point at $y=0$, with separation $r$ along the wall. The factor relating $f_m(0)$ and $\psi_m(0)$ cancels in ratios of residues, and odd continuum modes vanish at the center. For the even modes we use full-line delta normalization, with large-$|z|$ amplitudes $\pi^{-1/2}$ for $m>0$. The relative continuum contribution to the static tensor Green function is then
\begin{align}\label{Green}
 \Delta_T(r)=\frac{1}{|\psi_0(0)|^2}\int_0^\infty\dd m\,|\psi_m(0)|^2e^{-mr}.
\end{align}
This holds because the three-dimensional Fourier transform of $({\boldsymbol p}^2+m^2)^{-1}$ is $e^{-mr}/(4\pi r)$, and dividing by the massless contribution cancels the common factor $1/(4\pi r)$. At large $r$ the exponential suppresses modes with $m\gg r^{-1}$, leaving a response that depends on the continuum near $m=0$.

The coefficient at the continuum threshold can be derived from the same integral that normalizes the massless mode. On $z\geq0$ let $g_m$ solve Eq.~\eqref{schrodinger} with $g_m(0)=\Omega(0)$ and $\partial_z g_m(0)=0$. Writing $g_m=\Omega v_m$ and integrating the mode equation twice with these initial data, we have
\begin{align}\label{volterra}
 v_m(z)=1-m^2\int_0^z\frac{\dd a}{\Omega^2(a)}\int_0^a\dd b\,\Omega^2(b)v_m(b).
\end{align}
In the overlap $k^{-1}\ll z\ll m^{-1}$ the first mass correction to $g_m$ has a growing part $-m^2\mathcal I z^{5/2}/(8d)$, with $d=k^{-3/2}$. Its coefficient follows from $\int_0^\infty\Omega^2\dd z=\mathcal I/2$ and $\Omega\sim d z^{-3/2}$. The first correction to $v_m$ is of order $(m/k)^2(kz)^4$, but it contributes to the inner integral in Eq.~\eqref{volterra} only at relative order $(mz)^2$, since the weight falls as $z^{-3}$. We match at $kz_*= (m/k)^{-\gamma}$ with $2/3<\gamma<1$, so that the growing term dominates the zero-energy decay while $mz_*\to0$.

For $U_T\sim15/(4z^2)$ the outer basis is $\sqrt z J_2(mz)$ and $\sqrt z Y_2(mz)$. Since $\sqrt z J_2(mz)\sim m^2z^{5/2}/8$, matching the value and derivative at $z_*$ gives coefficients tending to $-\mathcal I/d$ and zero, respectively. To control the remainder in $U_T$, we write $\xi=kz$ and $\epsilon=m/k$. The Bessel pair has constant Wronskian $2/\pi$, and in variation of constants the entries of the coefficient matrix are, up to a constant, products of two basis functions times the $O(\xi^{-4})$ remainder. On $\xi_*\leq\xi\leq\epsilon^{-1}$ the three products with this remainder are bounded by constants times $\epsilon^4\xi$, $\xi^{-3}$, and $\epsilon^{-4}\xi^{-7}$. Their integrals are $O(\epsilon^2)$, $O(\epsilon^{2\gamma})$, and $O(\epsilon^{6\gamma-4})$, all of which vanish in the limit. Beyond $\epsilon^{-1}$ the large-argument Bessel asymptotics show that the integral is $O(\epsilon^2)$. The limiting coefficients therefore persist to infinity.

The asymptotic amplitude of $g_m$ is $(\mathcal I/d)\sqrt{2/(\pi m)}[1+o(1)]$. We rescale it to $1/\sqrt{\pi}$ and divide the resulting central density by $|\psi_0(0)|^2=P(0)/\mathcal I$. The relative spectral weight as $m/k\to0$ is then
\begin{align}
 \frac{|\psi_m(0)|^2}{|\psi_0(0)|^2}&=\frac{m}{2k^3\mathcal I}\,[1+o(1)].\label{threshold}
\end{align}
This weight vanishes linearly with $m$. Inserting Eq.~\eqref{threshold} into Eq.~\eqref{Green} and using $\int_0^\infty m e^{-mr}\dd m=1/r^2$, we find the leading correction for $kr\to\infty$,
\begin{align}
 \Delta_T(r)&=\frac{1+o(1)}{2k^3\mathcal I\,r^2}.
\end{align}
The coefficient of $(kr)^{-2}$ is $1/(2k\mathcal I)$, and in the Einstein limit $\Delta_T(r)\sim 1/[4(kr)^2]$. This result applies to the tensor projection of the Green function. The Newtonian potential of general matter also requires the response of the constrained metric components and of any matter scalar that couples to the source.

The comparison can be repeated with a matched local curvature-squared term. We use the same $A(y)$, replace $\mathcal F(\Box)$ by the constant $F_0=\mathcal F(0)$, and reconstruct the matter potential for this local action. A constant form factor has no operator variation, so $I$ and $J$ vanish. With $W=F_0X$ the tensor kinetic coefficient becomes $P_{\rm loc}=1+56 k^2 F_0 s$. Substituting $W=28k^2 F_0s$ into Eq.~\eqref{kinetic}, we obtain the local scalar gradient, namely
\begin{align}
 \frac{\phi_{\rm loc}'{}^2}{M_5^3k^2s}=3+56k^2 F_0(7s-2).
\end{align}
The potential that supports the same warp factor in the local model is then fixed by Eq.~\eqref{V},
\begin{align}
 \frac{V_{\rm loc}}{M_5^3k^2}&=-6+\frac{15}{2}s+28 k^2 F_0 s(21s-10).\label{matchedmatter}
\end{align}
Both positivity conditions hold at the three benchmark couplings. For the normalization we insert $P_{\rm loc}$ into Eq.~\eqref{zero} and integrate the terms proportional to $s$ and $s^2$, which gives
\begin{align}
 k\mathcal I_{\rm loc}&=2+\frac{2
 24}{3} k^2 F_0.
\end{align}
The contribution missed by matching at zero eigenvalue is the difference between the exact nonlocal normalization and this value,
\begin{align}
 k(\mathcal I-\mathcal I_{\rm loc})&=\frac{224}{15}k^2\big[\mathcal F(0)-\mathcal F(-4k^2)\big].\label{matchednorm}
\end{align}
The difference is negative for $\alpha,\ell>0$, because in Eq.~\eqref{heatform} the factor $1-e^{-4k^2v}$, which is positive for $v>0$, multiplies the nonpositive weight $w(v)$. Both kinetic coefficients tend to one asymptotically. The two tensor potentials therefore have the same leading asymptotic term, and the threshold coefficient for the local wall is $1/(2k\mathcal I_{\rm loc})$.

The scalar sector of the local model has to be checked separately. For $F_0\ne0$ the local vacuum trace equation takes the form $(\bar\Box-m_{\rm loc}^2)\delta R=0$, which describes an extra scalar mode of squared mass
\begin{align}
 \frac{m_{\rm loc}^2}{k^2}&=5+\frac{3}{16k^2 F_0}.
\end{align}
At $\alpha=0.08$ and $0.16$, the ratio is $-156.36$ and $-76.95$, respectively, below the Breitenlohner-Freedman bound $m^2/k^2\geq-4$ in $\AdS_5$~\cite{bf}. The matched local model is therefore useful as a tensor comparison, but its asymptotic scalar sector is unstable at these couplings. The full form factor in Eq.~\eqref{adstrace} removes this extra vacuum pole.

\begin{figure}[tbp]
 \centering
 \includegraphics[width=0.98\linewidth]{coupling_legend.pdf}\par
 \subfloat[Continuum weight\label{fig:continuum-weight}]{%
  \includegraphics[width=0.49\linewidth]{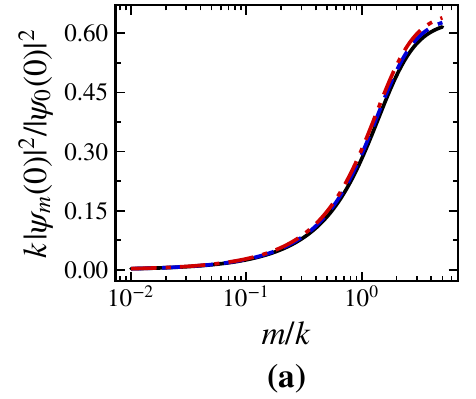}}\hfill
 \subfloat[Threshold comparison\label{fig:continuum-threshold}]{%
  \includegraphics[width=0.49\linewidth]{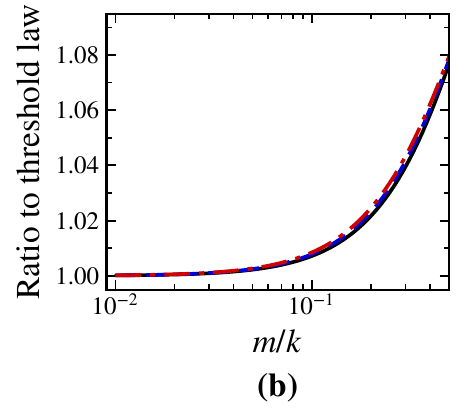}}
 \caption{Even continuum tensor coupling to the center of the wall. Panel (a) shows the weight divided by the zero-mode residue and multiplied by $k$. In panel (b) the continuum coupling is divided by its leading small-mass expression in Eq.~\eqref{threshold}, and the three curves tend to one as the mass decreases.}
 \label{fig:continuum}
\end{figure}

Figure~\ref{fig:continuum} compares the threshold law with the numerical spectrum. We integrate Eq.~\eqref{SL} with $f_m(0)=1$ and $f_m^\prime(0)=0$, match $\Omega f_m$ and its $z$ derivative to the Bessel pair at $kz=\max(60,28k/m)$, and apply the full-line normalization. At $m/k=0.01$, the ratio of the numerical weight to Eq.~\eqref{threshold} ranges from $1.00013$ to $1.00016$ across the three walls. At $\alpha=0.16$, replacing $28k/m$ with $55k/m$ and tightening the relative integration tolerance from $10^{-10}$ to $10^{-12}$ changed the weights by less than $5\times10^{-8}$ in relative terms at $m/k=0.01,\,0.10,\,1.0$.

At short distance the tensor response is determined by the large-$m$ states. To find their amplitude, we treat $U_Tg_m$ as a source in the free wave equation. With $g_m(0)=\Omega(0)$ and $\partial_z g_m(0)=0$, the corresponding integral equation is
\begin{align}
 g_m(z)=\Omega(0)\cos(mz)+\frac1m\int_0^z\dd a\,\sin[m(z-a)]U_T(a)g_m(a).
\end{align}
Since $U_T$ is integrable, the integral correction is uniformly $O(k/m)$ in units of $\Omega(0)$, and the full-line scattering normalization gives $|\psi_m(0)|^2\to1/\pi$. Equation~\eqref{Green} then implies $\Delta_T(r)\sim\mathcal I/[\pi P(0)r]$ as $kr\to0$. The projected static Green function thus has the five-dimensional $r^{-2}$ behavior at short distance. The form factor changes the tensor coupling through the background but retains this spin-2 power law.

\section{Vector and scalar perturbations}\label{s5}

In this section, we show that the brane supports no normalizable vector mode, derive the coupled equations for the scalar fluctuations of the metric and the matter field, and reduce them at spacelike momenta. For the vector we use the gauge in which the induced metric has no vector deformation. The shift is $B^\mu$ with $\partial_\mu B^\mu=0$, and the normal lapse is unity, so that $g_{y\mu}=e^{2A}B_\mu$ and $g_{yy}=1+e^{2A}B_\mu B^\mu$ with $B_\mu=\eta_{\mu\nu}B^\nu$. Keeping the quadratic term in $g_{yy}$ fixes the lapse along the entire variation. The extrinsic curvature in this gauge is
\begin{align}
 K_{\mu\nu}=e^{2A}\left[A'\eta_{\mu\nu}-\frac12(\partial_\mu B_\nu+\partial_\nu B_\mu)\right].
\end{align}
Along this vector path the volume element and $\Box f(y)$ are fixed and $\delta R$ vanishes. The Codazzi projection gives $\delta R_{n\mu}=-\Box_4 B_\mu/2$. With $S_{\mu\nu}=\partial_\mu B_\nu+\partial_\nu B_\mu$, the vector part of the tangential Ricci tensor is $e^{2A}(S_{\mu\nu}'+4A'S_{\mu\nu})/2$, and $\delta(\nabla_\mu\nabla_\nu W)=-e^{2A}W'S_{\mu\nu}/2$. For nonzero four-momentum the normal projection then requires the transverse shift to satisfy the massless wave equation on each slice,
\begin{align}
 \Box_4 B_\mu&=0.
\end{align}
How its amplitude varies along the extra dimension is fixed by the tangential projection,
\begin{align}
 (e^{4A}P B_\mu)'&=0.\label{vector}
\end{align}
On the branch with $P>0$, the quadratic vector kinetic measure is $e^{4A}P\,\dd y$, as follows from the term quadratic in the traceless part of $K_{\mu\nu}$. By Eq.~\eqref{vector} the formal zero mode is proportional to $e^{-4A}/P$. Its norm is therefore proportional to $\int \dd y\,e^{-4A}/P$, which diverges at both ends, and there is no localized spin-1 state.

For scalar perturbations at nonzero four-momentum we use longitudinal gauge and write the metric as $g_{\mu\nu}=e^{2A}(1+2\Psi)\eta_{\mu\nu}$, $g_{yy}=1+2\Phi$, and $g_{y\mu}=0$, where $\Phi$ is a perturbation of the unit background lapse. Bars denote operators evaluated on the wall. Since the reference curvature $R_\infty$ is fixed, $\delta X=\delta R$. The variations of the intrinsic curvature, the normal curvature terms, and the slice Laplacian of the lapse add up to
\begin{align}
 \delta R=-e^{-2A}\Box_4(6\Psi+2\Phi)-8\Psi''-40A'\Psi'+8A'\Phi'-2R\Phi.\label{scalarR}
\end{align}
The perturbation also changes the operator acting on the background. For a scalar $f(y)$, varying the divergence form of the d'Alembertian gives
\begin{align}
 (\delta\Box)f&=-2\Phi\,\bar\Box f+(4\Psi'-\Phi')f'.\label{scalarbox}
\end{align}
The heat profile therefore changes in two ways. Its initial value changes by $\delta R$, and its evolution is modified by $\delta\Box$. By Eq.~\eqref{duhamel}, these contributions enter as
\begin{align}
 \delta X_v&=e^{v\bar\Box}\delta R+\int_0^v\dd b\,e^{b\bar\Box}(\delta\Box)X_{v-b}.\label{scalarheat}
\end{align}
Since the weight $w(v)$ depends only on the fixed parameters of the theory, the variation passes through the integral,
\begin{align}
 \delta W&=\int_0^\infty\dd v\,w(v)\delta X_v.\label{deltaW}
\end{align}
In a Fourier sector with $\Box_4=m^2$ the operator inside Eq.~\eqref{scalarheat} is $\bar\Box=e^{-4A}\partial_y(e^{4A}\partial_y)+m^2 e^{-2A}$, and in the Euclidean prescription the last term is $-p_E^2e^{-2A}$. For finite four-momentum it acts as a position-dependent multiplication operator, so the static diagonalization gives only the background kernel. The heat integrals here use the Euclidean operator, which is bounded above. We discuss the timelike case at the end of the section.
The traceless part of $\delta R_{\mu\nu}$ is the traceless double slice derivative of $-(2\Psi+\Phi)$, and the corresponding metric equation fixes the lapse perturbation in terms of $\Psi$ and $\delta W$,
\begin{align}
 P(2\Psi+\Phi)+2\delta W&=0.\label{scalarTF}
\end{align}
The normal momentum constraint relates the same metric variables to the matter perturbation. With the Codazzi equation and the symmetry of the heat integral under $b\leftrightarrow v-b$, it takes the form
\begin{align}
 &-3P(\Psi'-A'\Phi)-2(\delta W'-A'\delta W-W'\Phi)\nonumber\\
       &\qquad -\int_0^\infty\dd v\,w(v)\int_0^v\dd b\,X'_{v-b}\delta X_b
           =M_5^{-3}\phi'\delta\phi.\label{scalarmom}
\end{align}
The equation for the scalar perturbation follows from varying Eq.~\eqref{matter} and using Eq.~\eqref{scalarbox} on the background field $\phi$,
\begin{align}\label{scalarpert}
 (\bar\Box-V_{\phi\phi})\delta\phi
    =2\Phi V_\phi-(4\Psi'-\Phi')\phi' .
\end{align}
The normal equation also involves the variations of $I$ and $J$. In $I$ the two derivatives are contracted with the inverse metric, whose variation $\delta g^{yy}=-2\Phi$ accounts for the last term in the expression
\begin{align}
 \delta I&=\int_0^\infty\dd v\,w(v)\int_0^v\dd b\,
      \big[X_b'(\delta X_{v-b})'+X_{v-b}'(\delta X_b)'-2\Phi X_b' X_{v-b}'\big].
\end{align}
For $J$ in Eq.~\eqref{IJ}, varying the two heat profiles produces the first two terms below, and the last term comes from the operator itself,
\begin{align}
 \delta J&=\int_0^\infty\dd v\,w(v)\int_0^v\dd b\,
      \big[(\delta X_b)\bar\Box X_{v-b}+X_b\bar\Box\delta X_{v-b}
                     +X_b(\delta\Box)X_{v-b}\big].\label{deltaIJ}
\end{align}
The mixed normal Einstein variation is $\delta G^y{}_y=12A'(\Psi'-A'\Phi)+3e^{-2A}\Box_4\Psi$. Together with $\delta R^y{}_y=\delta G^y{}_y+\delta R/2$, it gives the gravitational part of the normal equation,
\begin{align}
 \delta\mathcal E^y{}_y
 &=\delta G^y{}_y-\frac12(W\delta R+X\delta W)
     +2W\left(\delta G^y{}_y+\frac12\delta R\right)+2R^y{}_y\delta W\nonumber\\
 &\quad +2\big[e^{-2A}\Box_4\delta W+4A'(\delta W)'
                    +(4\Psi'-8A'\Phi)W'\big]+\frac{\delta J-\delta I}{2}.
\end{align}
The linearized constraint is completed by the corresponding variation of the normal stress,
\begin{align}\label{scalar_normal}
 \delta\mathcal E^y{}_y=M_5^{-3}\big[\phi'\delta\phi'-\Phi\phi'^2-V_\phi\delta\phi\big].
\end{align}
The coefficients of $\delta I$ and $\delta J$ can be checked by taking the trace over all five dimensions, which gives
\begin{align}
 -\frac32\delta R+\left(2R_\infty-\frac12X\right)\delta W-\frac12 W\delta R
     +8\bar\Box\delta W+8(\delta\Box)W+\frac32\delta I+\frac52\delta J\nonumber\\
 \hspace{4em}= M_5^{-3}\big[-3\phi'\delta\phi'+3\Phi\phi'^2-5V_\phi\delta\phi\big].\label{scalar_trace}
\end{align}
In the vacuum limit this trace reduces to Eq.~\eqref{adstrace}, and the matter scalar decouples with mass squared $5k^2$. In the interior the background gradients in the heat variations couple the trace and matter equations, and the tensor factorization and the asymptotic pole test leave the sign and spectrum of the coupled wall scalar operator open.

At spacelike momentum, the scalar equations can be reduced by eliminating the lapse and matter perturbations. For nonzero Euclidean momentum we set $\sigma=p_E^2/k^2$ and use $L_\sigma=L-\sigma/s$. Here $g=A_u$ and $h=\varphi_u$ refer to the exact reconstructed wall. We write $\beta=\delta W/P$ and $Y=\Psi+2\beta/3$, so that $\Psi=Y-2\beta/3$ and Eq.~\eqref{scalarTF} fixes $\Phi=-2Y-2\beta/3$. Two heat integrals remain after this change of variables. The first pairs the perturbed heat profile with the normal derivative that appears in Eq.~\eqref{scalarmom},
\begin{align}
 \mathcal S=\int_0^\infty\dd v\,w(v)\int_0^v\dd b\,\delta X_b\,\frac{X'_{v-b}}{k}.
\end{align}
The second comes from $\delta J$ and contains the background Laplacian,
\begin{align}
 \mathcal T=\int_0^\infty\dd v\,w(v)\int_0^v\dd b\,\delta X_b\,\frac{\bar\Box X_{v-b}}{k^2}.\label{scalarST}
\end{align}
Once $\Phi$ is eliminated with Eq.~\eqref{scalarTF}, the momentum constraint determines the dimensionless matter fluctuation $\delta\varphi=\delta\phi/M_5^{3/2}$,
\begin{align}
 h\,\delta\varphi=-3P Y_u-(6Pg+2P_u)Y-\frac83 P_u\beta-\mathcal S .
 \label{scalardeltaphi}
\end{align}
Dividing by $h$ is regular at each finite point of the monotone wall, including the core. The heat integrals in the normal equation can also be simplified. In Eq.~\eqref{deltaIJ} the terms with $\bar\Box\,\delta X_{v-b}$ and $(\delta\Box)X_{v-b}$ combine into the heat-time derivative of $\delta X_{v-b}$, and integration by parts in $b$ gives $\delta J=2k^2\mathcal T+X\delta W-W\delta R$. For $\delta I$ the product rule yields $\delta I/k^2=2(\mathcal S_u+4g\mathcal S-\mathcal T)-2\Phi I/k^2$, where the term $\mathcal S_u$ cancels against the derivative of Eq.~\eqref{scalardeltaphi} in the matter source. With $q_h=h_u/h$ for the logarithmic derivative of the scalar gradient, the reduced normal equation is
\begin{align}\label{scalarreduced}
 3P(Y_{uu}-\sigma Y/s)+[6P(g-q_h)+9P_u]Y_u\nonumber\\
 +C_Y Y+C_\beta\beta+2\mathcal T-(8g+2q_h)\mathcal S=0.
\end{align}
The background coefficient of the terms proportional to $Y$ is
\begin{align}
 C_Y&=12P(g_u-gq_h)+(12g-4q_h)P_u+4P_{uu}.
\end{align}
For the form-factor perturbation $\beta$ the coefficient is
\begin{align}
 C_\beta&=-6P g_u+\left(2g-\frac{16}3q_h\right)P_u+\frac{10}{3}P_{uu}.
\end{align}
The second equation for $Y$ and $\beta$ is obtained by evaluating $\delta W$ in Eq.~\eqref{deltaW} on these two fields and imposing $P\beta=\delta W$. The two equations close because the background Bianchi identity propagates the remaining ones. At nonzero slice momentum the tangential divergence fixes the diagonal slice residual after the traceless and momentum constraints hold, and the normal divergence then enforces the scalar matter equation wherever $h\ne 0$.

In the Einstein limit the heat terms vanish, $\beta=0$, and $q_h=g$, so Eq.~\eqref{scalarreduced} reduces to
\begin{align}
 \left[-\partial_u^2+4+\frac{\sigma}{s}\right]Y=0.
 \label{scalareinstein}
\end{align}
Its quadratic form is $\int \dd u\,[|Y_u|^2+(4+\sigma/s)|Y|^2]$ for normalizable profiles with the endpoint term zero. This excludes a spacelike zero for $\sigma>0$ and provides a local check on the longitudinal reduction~\cite{giovannini}.

We evaluate the nonlocal pair using the static and Euclidean spectra on finite intervals. Numerically we decompose $x=X/k^2$ as $x=\sum_j x_j$ with $Lx_j=\lambda_j x_j$, and we let $f(\lambda)=k^2\mathcal F(k^2\lambda)$. On the Euclidean operator the notation $f[L_\sigma,\lambda_j]$ means the divided difference $(f(\mu)-f(\lambda_j))/(\mu-\lambda_j)$ acting at spectral value $\mu$, with repeated arguments given by the continuous limits $f[\lambda,\lambda]=f^\prime(\lambda)$ and $f[\lambda,\lambda,\lambda]=f^{\prime\prime}(\lambda)/2$. We also write $\delta x=\delta R/k^2$ and $\delta L=\delta\Box/k^2$. The curvature variation is acted on directly by $f(L_\sigma)$, whereas the operator variation introduces a divided difference for each static mode,
\begin{align}
 \delta W&=f(L_\sigma)\delta x+\sum_j f[L_\sigma,\lambda_j]\,\delta L\,x_j.
\end{align}
In both heat integrals, each background mode $x_j$ multiplies a common function $Z_j$. The two ordered heat integrations introduce a second divided difference, so this function is
\begin{align}
 Z_j&=f[L_\sigma,\lambda_j]\,\delta x+\sum_l f[L_\sigma,\lambda_j,\lambda_l]\,\delta L\,x_l.
\end{align}
The normal derivative in $\mathcal S$ acts on $x_j$, and the corresponding sum is
\begin{align}
 \mathcal S&=\sum_j x_{j,u}\,Z_j.
\end{align}
In Eq.~\eqref{scalarST} it is the Laplacian that acts on the static modes, and each of them contributes its eigenvalue $\lambda_j$,
\begin{align}
 \mathcal T&=\sum_j\lambda_j x_j\,Z_j.\label{scalarDD}
\end{align}
The momentum dependence of $L_\sigma$ is retained in this way throughout the heat evolution. To check the heat integrals numerically we use sine collocation on $|u|\leq U$, with Dirichlet conditions for $Y$ and $\beta$. The conjugated heat operator on this interval is $s L_\sigma s^{-1}=\partial_u^2-4+6s-\sigma/s$. When evaluating $\delta x$ we group the second derivatives into the same $L_\sigma$ used in the heat kernel, so that Eq.~\eqref{scalarR} reads
\begin{align}
 \delta x&=-8L_\sigma Y-24gY_u+\left(4R/k^2-6\sigma/s\right)Y+\frac{16}{3}L_\sigma\beta+\frac{4R}{3k^2}\beta.
\end{align}
Grouped in this way, the calculation avoids imposing a discrete product rule on the collocation matrices. As an independent check of the divided differences at $\tau=0.10$, $\alpha=0.16$ and $U=6$, we used 108 even Dirichlet basis functions on $|u|\leq9$ for the static modes in Eq.~\eqref{scalarDD} and integrated the perturbed heat equation directly on the smaller interval for $Y=s^3\cos(\pi u/12)$ and $\beta=Y\tanh u$. At $\sigma=10^{-6},\,10^{-2},\,10^{-1}$ the direct integration and the spectral calculation agreed to within $10^{-10}$ for $\delta W$ and $10^{-6}$ for $2\mathcal T-(8g+2q_h)\mathcal S$. This tests the heat integrals on the chosen profiles. The spectrum of the coupled scalar equations remains open.

For real timelike mass $m>0$, the term $m^2e^{-2A}$ grows at both ends, and the heat operator is unbounded above on compactly supported test functions in the static weighted space. After conjugation by $s$, the two independent solutions at fixed spectral parameter behave at either end as $e^{-|u|/2}\exp[\pm i(m/2k)e^{|u|}]$, and both are square-integrable in $\dd u$. Self-adjointness thus requires boundary data, with one condition at each end for separated conditions. For $\alpha,\ell>0$ the magnitude of the form factor also grows doubly exponentially along the positive real spectral axis. In this sense, the scalar spectrum and the signs of the kinetic residues can be determined only once the domain and continuation of the Lorentzian Green function are specified.

\section{Conclusions}\label{s6}

We have studied how a nonlocal curvature term affects a smooth five-dimensional brane with warp factor $e^A=\sech(ky)$. The scalar field and its potential follow from the two independent metric equations, with the full form factor and the variation of the d'Alembertian retained. We proved that the kink is monotone and the tensor kinetic term is positive throughout the bulk whenever $\alpha(e^{7\tau}-1)<\log(11/9)$.

For the three walls we studied at $\tau=0.10$, increasing $\alpha$ reduces the field excursion and the central energy density, while the vacuum energy remains $-6M_5^3k^2$ and the scalar mass squared remains $5k^2$ at both ends. If the Einstein potential is kept fixed instead, no regular first-order deformation has flat slices and the same asymptotic vacua. Lowering the central barrier by the amount determined in Sec.~\ref{s3} permits one without shifting either vacuum.

The brane localizes one massless graviton at the threshold of a gapless continuum. Its normalization integral $\mathcal I$ fixes both $M_4^2$ and the leading continuum correction to the static tensor Green function, so at fixed geometry a smaller $\mathcal I$ means a lower effective Planck mass and a larger relative contribution of the continuum at large distances. At the two nonzero couplings studied here, the matched local model has an unstable scalar pole in the asymptotic vacuum, and the full form factor removes it. We found no normalizable vector zero mode. Scalar stability is still to be established, and this requires control of the infinite-interval limit, a prescription for the timelike operator, and the signs of the pole residues. Scalar modes and constrained metric components also enter the response to general matter.

\section*{Acknowledgment}

This work was supported in part by the São Paulo Research Foundation (FAPESP) through the grant 2025/05176-7 (F. C. E. Lima), and by the National Council for Scientific and Technological Development (CNPq) with grant 151845/2025-5 (F. M. Belchior).

\section*{Conflicts of interest}

The authors declare that they have no competing interests.

\bibliography{references}
\end{document}